\documentclass[aps,prl,reprint,amsmath,amssymb,nofootinbib]{revtex4-2}
\usepackage[T1]{fontenc}
\usepackage{lmodern,microtype}
\usepackage[hidelinks,bookmarksnumbered=true]{hyperref}
\newcommand{\letterpart}[2]{%
  \par\addvspace{11pt}\pdfbookmark[0]{Part #1. #2}{part-#1}%
  {\centering\large\bfseries Part #1.\enspace #2\par}%
  \nobreak\vspace{-3pt}\nobreak}
\hypersetup{pdftitle={Symmetry and Locality Fix the Yang--Mills and Graviton Wavefunctions in de Sitter Space},pdfauthor={Yuyu Mo}}
\newcommand{\p}{\mathbf p}
\newcommand{\q}{\mathbf q}
\newcommand{\e}{\mathbf e}
\newcommand{\PP}{\mathbf P}
\newcommand{\QQ}{\mathbf Q}
\newcommand{\LL}{\mathbf L}
\newcommand{\ii}{\mathrm i}
\newcommand{\dd}{\mathrm d}
\newcommand{\id}{\mathbf 1}
\newcommand{\ord}{\operatorname{ord}}

\newcommand{\proj}{\boldsymbol{\Pi}}
\newcommand{\calB}{\mathcal B}
\newcommand{\calE}{\mathcal E}
\newcommand{\tr}{\operatorname{tr}}
\newcommand{\tp}{\mathsf T}
\newcommand{\topic}[1]{\par\emph{#1.}---\ignorespaces}
\newcommand{\condition}[2]{\par\noindent\textit{(#1) #2.}\enspace\ignorespaces}
\newcommand{\gravproj}{\boldsymbol{\Lambda}}
\newcommand{\TT}{\mathrm{TT}}
\newcommand{\uu}{\mathbf u}

\newcommand{\EE}{E_{{T}}}

\begin{document}
\title{Symmetry and Locality Fix the Yang--Mills\texorpdfstring{\\}{ }{and Graviton Wavefunctions} in de Sitter Space}
\author{Yuyu Mo}
\email{moyuyu@itp.ac.cn}
\affiliation{New Cornerstone Laboratory, Institute of Theoretical Physics, Chinese Academy of Sciences, Beijing 100190, China}
\begin{abstract}
We show that boundary conformal symmetry, gauge invariance, and locality uniquely determine the full tree-level Yang--Mills {and graviton wavefunctions} in four-dimensional de Sitter space at arbitrary multiplicity. Within a rational ansatz with {minimal} power counting, we specify only where poles may occur and their maximal orders, leaving all residues undetermined. The key step is to establish that any ambiguity must be even under independent sign flips of internal momentum magnitudes. The special conformal Ward identities leave too few powers of momentum for a nonzero odd contribution to satisfy gauge invariance. Locality then excludes all partial-energy poles in the ambiguity, and the remaining freedom vanishes. Thus, tree-level factorization emerges from boundary symmetries and locality without imposing any factorization or cutting identity.
\end{abstract}
\maketitle

\section{Introduction}\label{sec:intro}

To what extent is unitarity an independent principle in determining the observables of a quantum field theory? Traditionally, in the flat-space $S$-matrix bootstrap, factorization on physical poles is treated as an essential dynamical input alongside Lorentz invariance and locality. Yet for tree-level Yang--Mills theory and gravity, gauge invariance and locality---encoded in minimal power counting and allowed pole locations---already suffice to uniquely fix scattering amplitudes at arbitrary multiplicity, with unitarity emerging as an output rather than an assumption~\cite{ART,Rodina}.

In de Sitter space, late-time correlation functions are encoded in the wavefunction of the universe. The de Sitter isometries act as conformal symmetries on the future boundary~\cite{Cosmo,Spin}, imposing conformal Ward identities on the wavefunction coefficients, while bulk unitarity manifests through cosmological cutting rules~\cite{Optical,Rules,SingleCut}. For gluons and gravitons~\cite{Cuts,Disc,Mellin,AllPlus,SelfDual,SDWard}, boundary gauge and diffeomorphism Ward identities link successive multiplicities starting from the two-point function~\cite{Spin,MP}. While these Ward identities tightly constrain the wavefunction coefficients, whether they alone can fully determine the wavefunction---including dynamical exchanges and contact interactions---remains a deep question.

To see the sharpness of this question, consider four-point exchange in the $12|34$ channel. Here, locality is encoded in the singularity structure of the wavefunction~\cite{Poly,Steinmann,Tubings}. Physical particle exchanges generate poles in the total and partial energies---notably appearing as $1/(E_T E_{12} E_{34})$, where $E_T = k_1+k_2+k_3+k_4$, $E_{12} = k_1+k_2+s$, $E_{34} = k_3+k_4+s$, and $s = |\mathbf{k}_1+\mathbf{k}_2|$---while the Bunch--Davies condition enforces the strict \emph{absence} of folded singularities at $k_1+k_2-s\to 0$ and $k_3+k_4-s\to 0$~\cite{Link}. Within minimal power counting, these poles carry characteristic maximal orders~\cite{Graviton4}. If we specify only their allowed locations and maximal orders, we face a deep puzzle: what fixes the subleading residues, and what determines the contact terms that carry no partial-energy poles{?}

In this Letter, we demonstrate that boundary symmetries and the singularity structure alone are sufficient. Within a rational ansatz with minimal power counting and no folded singularities, the boundary conformal and gauge/gravitational Ward identities uniquely determine the tree-level gluon and graviton wavefunctions in $\mathrm{dS}_4$ {at arbitrary multiplicity.} The proof requires no bulk action, no factorization residues, and no cutting rules. Crucially, as we discuss later, this uniqueness holds even without imposing tree-level compatibility of internal poles.

\letterpart{I}{Yang--Mills Theory}

\begingroup
\setlength{\abovedisplayskip}{5pt plus 2pt minus 2pt}
\setlength{\belowdisplayskip}{5pt plus 2pt minus 2pt}
\setlength{\belowdisplayshortskip}{4pt plus 1pt minus 2pt}
\section{Boundary data and the bootstrap}\label{setup}

Let $a_i(\mathbf x)=\lim_{\eta\to0^-}A_i(\eta,\mathbf x)$ be the boundary gauge field in $\mathrm{dS}_4$, with $\dd s^2=\eta^{-2}(-\dd\eta^2+\dd\mathbf x^2)$. Expanding the Bunch--Davies wavefunction in the boundary field $a_i(\p)=a_i^b(\p)T^b$ defines the connected, color-ordered coefficients $J_n$ at tree level,
\begin{equation}
\begin{aligned}
 \log\frac{\Psi[a]}{\Psi[0]}
 &=-\sum_{n=2}^{\infty}\frac{1}{n}
   \int_{\p_1,\ldots,\p_n}
   (2\pi)^3\delta^{(3)}\!\Big(\sum_{r=1}^n\p_r\Big) \\
 &\quad\times J_n^{i_1\cdots i_n}(\p_1,\ldots,\p_n)\\
 &\quad\times\tr\!\big[a_{i_1}(-\p_1)\cdots a_{i_n}(-\p_n)\big],
\end{aligned}
\label{wavefunction}
\end{equation}
where $a_i(\mathbf x)=\int_{\p}e^{\ii\p\cdot\mathbf x}a_i(\p)$ and $\int_{\p}\equiv\int\dd^3\p/(2\pi)^3$. The factor $1/n$ accounts for cyclicity of the trace. Each $J_n$ includes $g^{n-2}$. For arbitrary polarizations $\e_i$ we write
\begin{equation}
 J_n(1,\ldots,n)=e_{1\,i_1}\cdots e_{n\,i_n}
 J_n^{i_1\cdots i_n}(\p_1,\ldots,\p_n).
 \label{contraction}
\end{equation}
Boundary symmetries fix the parity-even two-point function up to normalization. With $k_i=|\p_i|$, we normalize it as
\begin{equation}
 J_2=k_1(\e_1\cdot\Pi_1\e_2),\qquad
 \Pi_i=\id-\frac{\p_i\p_i^{\mathsf T}}{k_i^2}.
 \label{two}
\end{equation}
The total energy is $E_T=\sum_i k_i$. An internal line separates two consecutive blocks $I$ and $I^c$ of at least two legs each. Its energy is $s_I=|\sum_{i\in I}\p_i|=s_{I^c}$, continued to complex momenta using the bilinear dot product.

For fixed $J_2$ and gauge coupling $g$, how much freedom remains in the higher-point coefficients $J_n$? We keep the boundary source, gauge algebra and local counterterms fixed and impose the following conditions for $n\ge3$.

\condition{1}{Boundary conformal symmetry}
The isometries of $\mathrm{dS}_4$ act on the future boundary as the three-dimensional conformal group, so $J_n$ transforms as a correlator of dimension-two spin-one currents. {We} require rotational invariance and
\begin{equation}
 {\sum_{i=1}^{n}}\p_i\cdot\partial_i J_n=(3-n)J_n,\qquad
 {\sum_{i=1}^{n}}K_i^\mu J_n=0,
 \label{conformal}
\end{equation}
where $\partial_i=\partial/\partial\p_i$ at fixed $\e_i$. {In both parts we differentiate the stripped coefficient with respect to all $n$ momenta before imposing $\sum_i\p_i=0$ (Appendix~\ref{app:conformal}).} The spin-one special conformal generator is~\cite{BMS}
\begin{align}
 K_i^\mu={}&p_i^\mu\partial_i^2-2(\p_i\cdot\partial_i+1)\partial_i^\mu
 \nonumber\\[-2pt]
 &+2(e_i^\mu\partial_{\e_i}^\nu-e_i^\nu\partial_{\e_i}^\mu)\partial_{i\nu}.
 \label{generator}
\end{align}

\condition{2}{Gauge Ward identities}
Invariance of~\eqref{wavefunction} under boundary gauge transformations $\delta a_j=\partial_{x^j}\omega+\ii g[a_j,\omega]$ links successive multiplicities. The commutator inserts $\omega$ on either side of $a_j$ in the color trace, yielding~\cite{Spin,ALM}
\begin{equation}
 \p_i\cdot\partial_{\e_i}J_n
   =g\big(J_{n-1}^{i\to i-1}-J_{n-1}^{i\to i+1}\big).
 \label{ward}
\end{equation}
In $J_{n-1}^{i\to j}$ the adjacent leg $j$ absorbs $\p_i$ at fixed polarization $\e_j$. Since $\e_j$ need not be transverse to $\p_j+\p_i$, the right-hand side requires the full lower-point tensor.

\condition{3}{Color ordering and discrete symmetries}
$J_n(1,\ldots,n)$ is cyclic in its arguments, linear in each polarization $\e_i$, and even under simultaneous reversal of all momenta and polarizations.

Given $J_{n-1}$, the Ward identities~\eqref{ward} fix all longitudinal components of $J_n$. The remaining freedom lies entirely in the transverse projection $\proj J_n$, where $\proj=\prod_i\Pi_i$.

{\condition{4}{Rationality and external regularity}}%
We choose a rational representative $\Psi_n$ with $\proj J_n=\proj\Psi_n$ and no isolated $k_i$ poles. {Its numerators are polynomials in the spatial momenta, polarizations, and external and internal momentum magnitudes.} {The full tensor $J_n$ may still have external poles.} We exclude distributions supported on exceptional kinematics.

\begingroup
\condition{5}{Locality and minimal power counting}
Following Refs.~\cite{ART,Rodina}, we count one power of momentum per cubic vertex and two inverse powers per propagator. An $n$-point cubic tree then has momentum degree
\[
 (n-2)-2(n-3)=4-n.
\]
We apply this counting to the whole tree and independently to each connected subgraph, leaving all pole coefficients undetermined.

\emph{(i) Total energy.} For a pole of order $b_T$ at $E_T=0$, write
\[
 \proj J_n=\frac{R_T}{E_T^{b_T}}+\cdots.
\]
The transverse gluon modes $e^{\ii k\eta}$ carry no extra powers of momentum in the far past~\cite{Spin}. We therefore impose the bound $4-n$ directly on $R_T$. Using dilatation invariance~\eqref{conformal}, we obtain
\[
 \deg R_T=3-n+b_T\leq 4-n
 \quad\Longrightarrow\quad b_T\leq1.
\]

\emph{(ii) Partial energies.} Consider a pole of order $b_I$ at $E_I=\sum_{i\in I}k_i+s_I=0$. We require that this pole be no stronger than the total-energy pole allowed for the corresponding subgraph in isolation. Counting the line of energy $s_I$ as an external leg gives $r+1$ legs, where $r=|I|$. Hence
\[
 3-(r+1)+b_I\leq4-(r+1)
 \quad\Longrightarrow\quad b_I\leq1.
\]
This counting constrains only the pole order. Its coefficient may depend on both sides of the channel.

More generally, let $E_U$ be the sum of the energies of the $L$ lines leaving a connected subgraph $U$, all with positive signs. The same counting gives
\[
 3-L+b_U\leq4-L
 \quad\Longrightarrow\quad b_U\leq1.
\]
Thus all total- and partial-energy poles are at most simple.
\par\endgroup

{We organize the allowed energy poles into} complete tubings $Q$ of planar cubic trees~\cite{Poly,Steinmann,Tubings}. Each $Q$ is a maximal family of nested or disjoint connected subgraphs $U$. We write
\begin{equation}
 \Psi_n=\sum_Q\frac{N_Q}{D_Q},\qquad
 D_Q=\prod_{U\in Q}E_U\prod_{I\,{\rm internal}}s_I^2.
 \label{trees}
\end{equation}
{The same bounds on poles in $E_U$ and $s_I$ apply to $J_n$.} We allow the extra $1/s_I^2$ factors because summing over the transverse polarizations of an exchanged gluon gives~\cite{Link}
\[
 \Pi_I^{ij}=\delta^{ij}-\frac{P_I^iP_I^j}{s_I^2},
 \qquad \PP_I=\sum_{i\in I}\p_i.
\]
\begingroup
Each complete tubing contains $2n-5$ energy denominators. Together with the $n-3$ internal projector denominators, this gives $\deg D_Q=4n-11$. Dilatation invariance then fixes
\begin{equation}
 \deg N_Q=3-n+\deg D_Q=3n-8.
 \label{power}
\end{equation}
\par\endgroup

\begingroup
\topic{External energy poles}
The projector in~\eqref{two} contains $1/k^2$. Can a double pole survive in $J_n$? For one external leg $(\p,\e)$, write
\[
 J_n=k^\alpha R+\cdots,\qquad k=|\p|,\qquad \alpha<0.
\]
On the right-hand side of~\eqref{ward}, either neighbor absorbs $\p$. Both terms are regular at a generic point of $k=0$ with $\p\ne0$, so $\p\cdot\partial_{\e}R=0$. The leading term from~\eqref{generator} is
\[
 \sum_i K_i^\mu J_n=\alpha k^{\alpha-2}\Big[
 \underbrace{(1-\alpha)p^\mu}_{\text{orbital}}
 -\underbrace{2(\p\cdot\e)\partial_{\e}^{\mu}}_{\text{spin}}
 \Big]R+\cdots.
\]
The conformal Ward identity~\eqref{conformal} therefore requires
\[
 (1-\alpha)p^\mu R=2(\p\cdot\e)\partial_{\e}^{\mu}R.
\]

Choose $\q,\mathbf r$ such that $\{\p,\q,\mathbf r\}$ form a basis. Since $R$ is linear in $\e$, we can write
\[
 R=A(\e\cdot\p)+B(\e\cdot\q)+C(\e\cdot\mathbf r).
\]
The left-hand side of the Ward identity is proportional to $p^\mu$. Comparing the coefficients of $q^\mu$ and $r^\mu$ on the right gives $B=C=0$. The $p^\mu$ component then gives
\[
 1-\alpha=2\qquad\Longrightarrow\qquad\alpha=-1.
\]
As in~\eqref{two}, the only possible pole is simple and its residue is longitudinal,
\[
 J_n=\frac{\e\cdot\p}{k}A+O(1).
\]
This pole vanishes for transverse polarizations.
\par\endgroup

\topic{Result}
For fixed $J_2$ and $g$, any two solutions of these five conditions agree at every multiplicity. {No flat-space amplitude, factorization residue, or cutting identity is required as input.}

\section{Three and four gluons without factorization}\label{four}

The gauge Ward identities determine the longitudinal components of $J_n$. How can they constrain the transverse components?

\topic{Three gluons}
At three points, locality allows only a simple pole in the total energy $E_T=k_1+k_2+k_3$. One-derivative power counting, parity, momentum conservation, and cyclicity then leave a single transverse core,
\begin{equation}
 \Psi_3(c)=-\frac{c}{E_T}\sum_{\rm cyc}
 (\e_1\cdot\e_2)\,\e_3\cdot(\p_1-\p_2).
 \label{threeansatz}
\end{equation}
Restoring the longitudinal terms via~\eqref{ward} and $J_2$ gives $J_3(c)=\proj\Psi_3(c)+J_3^{\rm longitudinal}$. Because $J_3(c)$ is rotationally invariant and has vanishing scaling weight, applying the full special conformal generator~\eqref{generator} {to all three legs} and then evaluating on transverse polarizations $\p_a\cdot\e_a=0$ yields
\begin{equation}
 \begin{aligned}
 &(K_1^\mu+K_2^\mu+K_3^\mu)J_3(c)\big|_{\p_a\cdot\e_a=0}\\
 &\qquad =2(c-g)\sum_{\rm cyc}\frac{k_3-k_2}{k_1^2}\,e_1^\mu(\e_2\cdot\e_3),
 \end{aligned}
 \label{threecwi}
\end{equation}
which vanishes generically only for $c=g$. Lifting each leg to a null four-momentum $p_i=(k_i,\p_i)$ and transverse four-polarization $\varepsilon_i=(\e_i\cdot\p_i/k_i,\e_i)$ with Minkowski product $u\cdot v=\mathbf u\cdot\mathbf v-u_0v_0$, the full three-point coefficient takes the compact form
\begin{equation}
 J_3=-\frac{g}{E_T}\sum_{\rm cyc}
 (\varepsilon_1\cdot\varepsilon_2)\,\varepsilon_3\cdot(p_1-p_2),
 \label{threefull}
\end{equation}
reproducing the flat-space cubic Yang--Mills numerator without assuming a cubic vertex.

\topic{Four gluons}
With $E_{ij}=k_i+k_j+s_{ij}$, the most general ansatz consistent with Sec.~\ref{setup} reads
\begin{equation}
 \Psi_4=\sum_{\rm cyc}
 \frac{N(1,2,3,4)}{E_T\,s_{12}^2 E_{12}E_{34}}.
 \label{fouransatz}
\end{equation}
We construct the numerator as
\[
 N=\sum_{r=0,2,4}\sum_{T\in\mathcal T_r}
 T\,P^{T}_{4-r}(k_1,k_2,k_3,k_4,s_{12},s_{23}),
\]
where $\mathcal T_r$ contains all contractions linear in each polarization with $r$ factors of $\e_i\cdot\p_j$. The three tensor classes of $\mathcal T_r$ are schematically
\[
 \underbrace{(\e\cdot\e)^2}_{r=0},\qquad
 \underbrace{(\e\cdot\e)(\e\cdot\p)^2}_{r=2},\qquad
 \underbrace{(\e\cdot\p)^4}_{r=4}.
\]
Each $P^{T}_{d}$ is an arbitrary homogeneous polynomial of degree $d$.

To recover the full $J_4$, we decompose one polarization at a time and use the gauge Ward identity~\eqref{ward} for each longitudinal component. This gives
\begin{equation}
 \begin{aligned}
 J_4 &= \proj\Psi_4 \\
 &\quad + g\sum_{i=1}^4 \frac{\e_i\cdot\p_i}{k_i^2}
 \Bigl({\textstyle\prod\limits_{j<i}}\Pi_j\Bigr)\!\bigl(J_3^{i\to i-1}-J_3^{i\to i+1}\bigr).
 \end{aligned}
 \label{fourcompletion}
\end{equation}
Each $\Pi_j$ projects $\e_j$ with respect to the original momentum $\p_j$ before the merger. The full three-point coefficient~\eqref{threefull} thus fixes the entire sum, leaving only the coefficients of $N$ to be determined.

With $J_3$ fixed, we solved the full gauge and conformal Ward identities for this ansatz and found no free parameters in $J_4$. We have also verified that the same bootstrap procedure uniquely fixes the five- and six-point coefficients to their Yang--Mills values. No factorization input was required.

\endgroup
\begingroup
\interfootnotelinepenalty=10000
\setlength{\abovedisplayskip}{5pt plus 2pt minus 2pt}
\setlength{\belowdisplayskip}{5pt plus 2pt minus 2pt}
\setlength{\belowdisplayshortskip}{4pt plus 1pt minus 2pt}
\section{Uniqueness for gluons from a cut-free difference}\label{even}

Consider two solutions $J_j$ and $\widetilde J_j$ that agree for $j<n$, with $n\ge4$. Write $\widetilde J_n=J_n+\Delta_n$. The sources in~\eqref{ward} cancel. The difference has degree $3-n$ and satisfies
\begin{equation}
 \p_a\cdot\partial_{\e_a}\Delta_n=0\quad(\forall a),\qquad
 {\sum_{i=1}^{n}}K_i^\mu\Delta_n=0 .
 \label{difference}
\end{equation}

\topic{The poles of $\Delta_n$}
Suppose for the moment that $J_n$ and $\widetilde J_n$ have identical single cuts in every internal channel. We will establish this fact from the Ward identities in Sec.~\ref{sign}, without invoking any cutting rule. The single cuts of their difference $\Delta_n$ therefore vanish, i.e.,
\begin{equation}
             \Delta_n(s_I)=\Delta_n(-s_I).
 \label{evenness}
\end{equation}
Here the sign of $s_I$ is flipped with all other roots and spatial momenta held fixed. Consider any partial energy $C+s_I$. A pole at $C+s_I=0$ would, by evenness, require a corresponding pole at $C-s_I=0$. Yet no allowed tree diagram contains such a denominator, since every internal energy enters with a positive sign. Consequently,
\begin{equation}
 \underset{C+s_I=0}{\operatorname{Res}}\,\Delta_n=0.
 \label{reflected}
\end{equation}
This eliminates all partial-energy poles.\footnote{Set $s=s_I$. Write $F(s)=\Delta_n(s)=N(s)/(C+s)$ and $F(-s)=N(-s)/(C-s)$, with $N$ regular at generic points of $s=\pm C$. Evenness gives $N(s)(C-s)=N(-s)(C+s)$. At $s=-C$, $2C\,N(-C)=0$, hence $N(-C)=0$ for $C\ne0$.}

The total energy $E_T=\sum_a k_a$, however, is invariant under every internal sign flip. A simple pole at $E_T=0$ therefore remains allowed.

\topic{Absence of double poles}
Besides $1/E_{{T}}$ and external $1/k_i$ factors, the ansatz~\eqref{trees} still allows a double pole at $s_I=0$ from the spatial projectors. Fix an internal channel $I$ containing $r=|I|\ge2$ external legs, with $\PP=\sum_{a\in I}\p_a$ and $s^2=\PP^2$. Near a generic nonzero null vector $\PP$,\footnote{We continue the spatial momenta to complex values and use the bilinear dot product. Thus $\PP^2=P_x^2+P_y^2+P_z^2$ can vanish even when $\PP\ne\mathbf 0$.} the Laurent expansion is
\begin{equation}
 \Delta_n=\frac{A_{-2}}{s^2}+\frac{A_{-1}}{s}+A_0+sA_1+\cdots .
 \label{null_laurent}
\end{equation}
We apply the special conformal Ward identity in Eq.~\eqref{difference} to the expansion~\eqref{null_laurent}, {keeping $s^2=(\sum_{a\in I}\p_a)^2$ when differentiating}. Since only generators in $I$ differentiate $s$, only they can produce an $s^{-4}$ term from $A_{-2}/s^2$. For a general leading term $s^\alpha A_\alpha$ with $\alpha\ne0$, collecting terms of order $s^{\alpha-2}$ gives (Appendix~\ref{app:conformal})
\begin{equation}
 \left[P_\nu J^{\mu\nu}-P^\mu\calE
 +\left(\frac{3-\alpha}{2}-r\right)P^\mu\right]A_\alpha = 0,
 \label{indicial_main}
\end{equation}
where $\calE=\sum_{a\in I}\p_a\cdot\partial_a$ and
\[
 J^{\mu\nu}=\sum_{a\in I}\left(p_a^\mu\partial_a^\nu-p_a^\nu\partial_a^\mu
 +e_a^\mu\partial_{\e_a}^\nu-e_a^\nu\partial_{\e_a}^\mu\right)
\]
generate dilatations and rotations in $I$. Choosing $\PP=\rho(1,\ii,0)$ ($\rho\ne0$) with $L_z=-\ii J^{xy}$, the $x$ component of~\eqref{indicial_main} yields
\begin{equation}
 (\mathcal E+L_z)A_\alpha
  =\left(\frac{3-\alpha}{2}-r\right)A_\alpha.
 \label{weights}
\end{equation}
In our rational ansatz, $\calE+L_z$ admits only integer eigenvalues (Appendix~\ref{app:conformal}), whereas a double pole ($\alpha=-2$) would require the half-integer weight $5/2-r$ in~\eqref{weights}. Hence $A_{-2}=0$.

Evenness now excludes the remaining $1/s_I$ term. {By Sec.~\ref{setup}, $\Delta_n$ has at most a simple pole in each external energy $k_i$.} We are therefore left with
\begin{equation}
 \Delta_n=\frac{V_n}{E_T\,k_1\cdots k_n},\quad
 \deg V_n=1+n+(3-n)=4.
 \label{quartic}
\end{equation}

\topic{Gauge invariance excludes the remaining ambiguity}
Can a quartic numerator satisfy all $n$ gauge Ward identities? By evenness we may replace each $s_I^2$ by $(\sum_{a\in I}\p_a)^2$. Using $k_i^2=\p_i^2$, we can then write
\begin{equation}
 \begin{aligned}
  V_n &= P_{\varnothing} + \sum_i k_i P_{\{i\}}
   + \sum_{i<j} k_i k_j P_{\{i,j\}} \\
  &\phantom{=}+ \sum_{i<j<l} k_i k_j k_l P_{\{i,j,l\}}
   + \sum_{i<j<l<m} k_i k_j k_l k_m P_{\{i,j,l,m\}},
 \end{aligned}
 \label{normbasis}
\end{equation}
where $P_{\varnothing}$, $P_{\{i\}}$, $P_{\{i,j\}}$, $P_{\{i,j,l\}}$, and $P_{\{i,j,l,m\}}$ are homogeneous polynomials of degree $4,3,2,1$, and $0$ in the spatial momenta $\p_a$ alone (free of all $k_i$, and multilinear in $\e_1,\ldots,\e_n$). For example, at five points a term $k_1(\e_1\cdot\e_2)(\e_3\cdot\p_1)(\e_4\cdot\p_2)(\e_5\cdot\p_3)$ contributes to $P_{\{1\}}$, and $k_1k_2k_3(\e_1\cdot\e_2)(\e_3\cdot\e_4)(\e_5\cdot\p_1)$ to $P_{\{1,2,3\}}$. Because each $k_i$ can be flipped independently ($k_i\to-k_i$) while $\e_a\to\p_a$ leaves all $k_i$ unchanged, each coefficient $P_S$ obeys all $n$ Ward identities separately.

At four points the longitudinal residues at $k_i=0$ already force $V_4=0$ (Appendix~\ref{app:direct}). For $n\ge5$, eliminate $\p_n$ by momentum conservation. For each $i<n$, any term in $P_S$ independent of $\p_i$ enters $P_S|_{\e_i=\p_i}=0$ linearly in $\p_i$ and must vanish; thus every surviving monomial contains each of $\p_1,\ldots,\p_{n-1}$ at least once, giving
\begin{equation}
 n-1\leq\deg P_S\leq4 .
 \label{allward}
\end{equation}
This forces $V_n=0$ for $n\geq6$. At $n=5$, only the degree-$4$ term $P_{\varnothing}$ can survive; with five polarizations and four momenta it is parity-odd, violating Condition~(3). Hence $\Delta_n=0$ for all $n\geq5$.

\endgroup
\begingroup
\setlength{\abovedisplayskip}{5pt plus 2pt minus 2pt}
\setlength{\belowdisplayskip}{5pt plus 2pt minus 2pt}
\setlength{\abovedisplayshortskip}{3pt plus 1pt}
\section{Unique single cuts for gluons from Ward identities}\label{sign}

Suppose there is a channel for which $\Delta_n(s_I)\ne\Delta_n(-s_I)$. Among all such channels, choose one with the fewest external legs on its smaller side. Denote this side by $I$ and write $r=|I|\ge2$, $\PP=\sum_{i\in I}\p_i$, and $s=s_I$ with $s^2=\PP^2$.

For every proper subchannel $J\subsetneq I$, we must have $\Delta_n(s_J)=\Delta_n(-s_J)$. Otherwise $J$ would give a counterexample to~\eqref{evenness} with fewer than $r$ legs. As shown in Sec.~\ref{even}, this evenness excludes poles at $s_J=0$ and all partial-energy poles involving $s_J$. We can replace any remaining $s_J^2$ by $(\sum_{j\in J}\p_j)^2$.

\begingroup
We can now isolate the possible pole at $\sum_{i\in I}k_i+s=0$ by keeping all other energies nonzero (Appendix~\ref{app:direct}). Since the remaining poles are at most simple, we can write locally
\begin{equation}
 \Delta_n(s)=\frac{N(s)}
 {s\bigl(\sum_{i\in I}k_i+s\bigr)\prod_{i\in I}k_i},
 \label{oddenergy}
\end{equation}
where $N(s)$ is regular. We make no assumption about how $N(s)$ changes under $s\to-s$.
\endgroup

\topic{The first odd term}
Subtracting the two Laurent expansions leaves only odd powers of $s$,
\begin{equation}
 h(s)=\Delta_n(s)-\Delta_n(-s)
 =2\left(\frac{A_{-1}}s+sA_1+\cdots\right).
 \label{firstodd}
\end{equation}
Since Eq.~\eqref{difference} holds for either sign of $s$, we have $\p_a\cdot\partial_{\e_a}h(s)=0$ for every leg and ${\sum_{i=1}^{n}}K_i^\mu h(s)=0$.

Let $\alpha$ be the first odd power with $A_\alpha\ne0$. At order $s^{\alpha-2}$ the conformal equation gives~\eqref{indicial_main} for $A_\alpha$. Choose $\PP=\rho(1,\ii,0)$ with $\rho\ne0$ and eliminate $\p_r=\PP-\sum_{i<r}\p_i$. The $x$ and $z$ components of~\eqref{indicial_main} then give (Appendix~\ref{app:conformal})
\begin{equation}
 (\calE+L_z)A_\alpha
 =\left(\frac{3-\alpha}{2}-r\right)A_\alpha,
 \qquad L_+A_\alpha=0 ,
 \label{oddweight}
\end{equation}
where $\calE$ and $\LL$ act on $\p_1,\ldots,\p_{r-1}$ and $\e_1,\ldots,\e_r$ at fixed $\PP$ (with $L_+=L_x+\ii L_y$).

\topic{Counting powers of momentum}
If $\alpha=-1$, the residue of $\Delta_n(s)$ in~\eqref{oddenergy} is
\begin{equation}
 A_{-1}=\lim_{s\to0}s\Delta_n(s)
 =\frac{N(0)}{\bigl(\sum_{i\in I}k_i\bigr)\prod_{i\in I}k_i}.
 \label{clearedweight}
\end{equation}
How many powers of momentum can $N(0)$ contain? By~\eqref{oddweight}, $A_{-1}$ has weight $2-r$. Each of the $r+1$ factors in the denominator of~\eqref{clearedweight} has weight one. Thus $N(0)$ has weight $(2-r)+1+r=3$ for every channel.

Let $j$ count powers of the channel momenta at fixed $\PP$, including one for each explicit $k_i$. At degree $j$ we have $j+m_z=3$, where $m_z$ is the $L_z$ eigenvalue. Since $L_+N(0)=0$, each homogeneous part is a highest-weight state with $m_z\ge0$. Thus $j\le3$.

The residues at $k_i=0$ are longitudinal. This lets us extract, term by term, either $k_i$ or a cross product with $\p_i$ on each leg. That accounts for $r$ powers. The remaining polynomial still obeys all $r$ gauge Ward identities and needs at least $r$ more powers (Appendix~\ref{app:direct}). A nonzero numerator would therefore require
\begin{equation}
 2r\le\deg_I N(0)\le3 .
 \label{degreeweight}
\end{equation}
Since $r\ge2$, this is impossible. Hence $A_{-1}=0$.

Could $h(s)$ start at $s$ or higher? For $\alpha\ge1$, Eq.~\eqref{oddweight} gives $A_\alpha$ weight at most $1-r$. Clearing both energy denominators in $h(s)$ now adds two powers instead of one. Including the $r$ external norms, the numerator again has weight at most $(1-r)+2+r=3$. The same contradiction excludes every higher odd power.

Thus $h(s)=0$, contradicting our choice of $I$. It follows that $\Delta_n(s_I)=\Delta_n(-s_I)$ for every channel. Section~\ref{even} then gives $\widetilde J_n=J_n$, completing the proof.
\endgroup

\letterpart{II}{Einstein Gravity}
\begingroup
\setlength{\abovedisplayskip}{5pt plus 2pt minus 2pt}
\setlength{\belowdisplayskip}{5pt plus 2pt minus 2pt}
\setlength{\belowdisplayshortskip}{4pt plus 1pt minus 2pt}
\section{Boundary data {for gravitons}}\label{gr:setup}

We write $\Psi[\gamma]$ for the Bunch--Davies wavefunction of the spatial metric $g=e^\gamma$ at the future boundary. Expanding its logarithm in powers of $\gamma_{ij}$ defines the connected graviton wavefunction coefficients $T_n$ at tree level,
\begin{equation}
\begin{aligned}
 \log\frac{\Psi[{\gamma}]}{\Psi[0]}{\bigg|_{\rm fin}}
 &=-\sum_{n=2}^{\infty}\frac{1}{n{!}}
   \int_{\p_1,\ldots,\p_n}
   (2\pi)^3\delta^{(3)}\!\Big(\sum_{r=1}^n\p_r\Big) \\
 &\quad\times {T}_n^{i_1{j_1}\cdots i_n{j_n}}(\p_1,\ldots,\p_n)\\
 &\quad\times {\gamma_{i_1j_1}(-\p_1)\cdots\gamma_{i_nj_n}(-\p_n)},
\end{aligned}
\label{gr:wavefunction}
\end{equation}
where ${\gamma_{ij}}(\mathbf x)=\int_{\p}e^{\ii\p\cdot\mathbf x}{\gamma_{ij}}(\p)$ and $\int_{\p}\equiv\int\dd^3\p/(2\pi)^3$.

{We contract each pair of indices with an arbitrary polarization vector $\e_a$,}
\begin{equation}
 {T}_n(1,\ldots,n)={\Bigl(\prod_{a=1}^n e_{a\,i_a}e_{a\,j_a}\Bigr)}
 {T}_n^{i_1{j_1}\cdots i_n{j_n}}.
 \label{gr:contraction}
\end{equation}
{Using the transverse projector $\Pi_{ij}$ introduced for gluons, we define the spin-two transverse traceless projector}
\[
 {\Lambda_{ij,kl}=\frac12\left(
 \Pi_{ik}\Pi_{jl}+\Pi_{il}\Pi_{jk}-\Pi_{ij}\Pi_{kl}\right).}
\]
Boundary symmetries fix the parity-even two-point function up to normalization. With ${k=|\p_1|=|\p_2|}$, we normalize it as
\begin{equation}
 {T_2=\frac{k^3}{4}\,e_1^i e_1^j\Lambda_{ij,kl}e_2^k e_2^l.}
 \label{gr:two}
\end{equation}
{For helicity polarizations, $\e_i^2=\e_i\cdot\p_i=0$, this reduces to $T_2=\tfrac14 k^3(\e_1\cdot\e_2)^2$.}

{Without color ordering, any partition into two sets of at least two legs defines a possible exchange channel.}

For fixed ${T}_2$, how much freedom remains in the higher-point coefficients ${T}_n$? We keep the boundary source, {its transformation law} and local counterterms fixed and impose the following conditions for $n\ge3$.

\condition{1}{Boundary conformal symmetry}
{Each insertion is a spin-two stress tensor of dimension three.} We require rotational invariance and
\begin{equation}
 {\sum_{i=1}^{n}}\p_i\cdot\partial_i {T}_n={3T}_n,\qquad
 {\sum_{i=1}^{n}}K_i^\mu {T}_n=0.
 \label{gr:conformal}
\end{equation}
With $\partial_i=\partial/\partial\p_i$ at fixed, {unrestricted} $\e_i$, the generator is
\begin{equation}
 K_i^\mu=p_i^\mu\partial_i^2-2{(\p_i\cdot\partial_i)}\partial_i^\mu
 +2(e_i^\mu\partial_{\e_i}^\nu-e_i^\nu\partial_{\e_i}^\mu)\partial_{i\nu}.
 \label{gr:generator}
\end{equation}

\condition{2}{Gravitational Ward identities}
Denote each external leg by $a\equiv(\p_a,\e_a\e_a)$, where $(\e_a\e_a)_{ij}=e_{a,i}e_{a,j}$, and extend $T_m$ multilinearly to arbitrary symmetric matrices $(\q,M)$ in any slot. We require invariance of~\eqref{gr:wavefunction} under boundary Weyl rescalings and spatial diffeomorphisms, $\Psi[g+\delta_\xi g]=\Psi[g]+O(\xi^2)$.

Under $g_{ij}=(e^\gamma)_{ij}$, a Weyl rescaling $g_{ij}\to e^{2\omega}g_{ij}$ acts simply as the shift $\delta_\omega\gamma_{ij}=2\omega\delta_{ij}$, so $T_n$ is traceless on every leg,
\begin{equation}
 \partial_{\e_a}^2 T_n=0,\qquad a=1,\ldots,n .
 \label{gr:traceless}
\end{equation}

An infinitesimal spatial diffeomorphism $x^i\mapsto x^i+\xi^i(\mathbf x)$ acts by $\delta_\xi g_{ij}=\xi^k\partial_k g_{ij}+g_{ik}\partial_j\xi^k+g_{jk}\partial_i\xi^k$. Expanding $\delta_\xi\gamma=\sum_{r\ge0}\delta_\xi^{(r)}\gamma$ in powers of $\gamma$ and passing to momentum space with Fourier modes $\xi_k(\mathbf x)=\ii e_{1k}e^{-\ii\p_1\cdot\mathbf x}$ and $\gamma_{ij}(\mathbf x)=\sum_{a\ge2}e_{a,i}e_{a,j}e^{-\ii\p_a\cdot\mathbf x}$ maps each order directly to a merged leg at momentum $\p_1$, $\p_1+\p_a$, $\p_1+\p_a+\p_b$, \ldots\ (Appendix~\ref{gr:app:ward}):
\begin{widetext}
\begin{equation}
 \begin{alignedat}{2}
  \delta_\xi^{(0)}\gamma_{ij}&=\partial_i\xi_j+\partial_j\xi_i
  &\quad&\longmapsto\quad (Y_1)_{ij}=p_{1i}e_{1j}+e_{1i}p_{1j},\\[4pt]
  \delta_\xi^{(1)}\gamma_{ij}&=\xi^k\partial_k\gamma_{ij}
  &\quad&\longmapsto\quad (Y_{1a})_{ij}=(\e_1\cdot\p_a)e_{a,i}e_{a,j}\\
   &\quad+\tfrac12\big[\gamma_{ik}(\partial_j\xi_k-\partial_k\xi_j)
                +(i\leftrightarrow j)\big]
  & &\phantom{\longmapsto\quad (Y_{1a})_{ij}=}
   +\tfrac12\big[e_{a,i}e_{a,k}(e_{1k}p_{1j}-p_{1k}e_{1j})
                +(i\leftrightarrow j)\big],\\[4pt]
  \delta_\xi^{(2)}\gamma&=\tfrac1{12}\big[\gamma,[\gamma,\delta_\xi^{(0)}\gamma]\big]
  &\quad&\longmapsto\quad Y_{1ab}=\tfrac1{12}\big([\e_a\e_a,[\e_b\e_b,Y_1]]
                +(a\leftrightarrow b)\big),\\[4pt]
  \delta_\xi^{(2k)}\gamma&=\frac{\mathfrak B_{2k}}{(2k)!}\,
   \operatorname{ad}_\gamma^{2k}(\delta_\xi^{(0)}\gamma)
  &\quad&\longmapsto\quad Y_{1a_1\cdots a_{2k}}
    =\frac{\mathfrak B_{2k}}{(2k)!}\sum_{\sigma\in S_{2k}}
    \operatorname{ad}_{\e_{a_{\sigma(1)}}\e_{a_{\sigma(1)}}}\!\cdots
    \operatorname{ad}_{\e_{a_{\sigma(2k)}}\e_{a_{\sigma(2k)}}}Y_1,
 \end{alignedat}
 \label{gr:Ymatrices}
\end{equation}
\end{widetext}
where $[A,B]_{ij}=A_{ik}B_{kj}-B_{ik}A_{kj}$, $\operatorname{ad}_A M=[A,M]$, and $\mathfrak B_{2k}$ are Bernoulli numbers (only even $r=2k\ge2$ appear beyond linear order).
Substituting this momentum-space variation $\delta_\xi\gamma$ into $\delta_\xi\log\Psi[\gamma]=0$ equates the $0$-th order insertion $T_n((\p_1,Y_1),2,\ldots,n)$---which equals $\p_1\cdot\partial_{\e_1}T_n$ since $Y_1=(\p_1\cdot\partial_{\e_1})(\e_1\e_1)$---to minus the sum of all higher-order mergers,
\begin{equation}
 \begin{aligned}
  &\p_1\cdot\partial_{\e_1}T_n(1,\ldots,n)
   =T_n\big((\p_1,Y_1),\,2,\ldots,n\big)\\
  &\quad=-\sum_{a=2}^n
    T_{n-1}\big((\p_1+\p_a,Y_{1a}),\,2,\ldots,\widehat a,\ldots,n\big)\\
  &\quad\phantom{=}-\!\!\sum_{2\le a<b\le n}\!\!
    T_{n-2}\big((\p_1+\p_a+\p_b,Y_{1ab}),\\[-3pt]
  &\hspace{6.8em}2,\ldots,\widehat a,\ldots,\widehat b,\ldots,n\big)
    -\cdots ,
 \end{aligned}
 \label{gr:fullward}
\end{equation}
where $\widehat a$ omits leg~$a$. At four points, for example,
\begin{equation}
 \begin{aligned}
  &T_4\big((\p_1,Y_1),\,2,3,4\big)\\
  &\quad=-\!\!\sum_{\rm cyc(234)}\!\Big[
    T_3\big((\p_1+\p_2,Y_{12}),\,3,4\big)\\[-2pt]
  &\hspace{5.7em}+T_2\big((\p_1+\p_2+\p_3,Y_{123}),\,4\big)\Big].
 \end{aligned}
 \label{gr:fourward}
\end{equation}
Even if $\e_a$ is transverse to $\p_a$, $Y_{1a}$ need not be transverse to $\p_1+\p_a$. The right-hand side therefore requires the full lower-point wavefunction coefficients.

\condition{3}{{Permutation symmetry}}
\begingroup
Sum over all labeled trees and impose
\begin{equation}
 T_n(\sigma(1),\ldots,\sigma(n))=T_n(1,\ldots,n)
 \quad(\sigma\in S_n).
 \label{gr:permutation}
\end{equation}
\endgroup

\condition{4}{{Parity and polarization dependence}}
\begingroup
The coefficient is parity even and linear in each symmetric polarization matrix $\e_i\e_i$,
\begin{align}
 T_n(\{-\p_i,\e_i\e_i\})&=T_n(\{\p_i,\e_i\e_i\}),\nonumber\\
 (\e_i\cdot\partial_{\e_i})T_n&=2T_n .
 \label{gr:parity}
\end{align}
\endgroup

\condition{5}{{Rationality and external regularity}}
We assume the wavefunction is rational and choose a representative $\Psi_n$ of its transverse traceless (TT) part with no isolated $k_i$ poles. With ${\gravproj}=\prod_i{\Lambda}_i$ {and $\Lambda_i=\Lambda(\p_i)$}, we require ${\gravproj T}_n={\gravproj}\Psi_n$ with
\begin{equation}
 \Psi_n=\sum_Q\frac{N_Q}{D_Q},\qquad
 {\deg N_Q=3+\deg D_Q}.
 \label{gr:rational}
\end{equation}
{Each $N_Q$ is a polynomial in spatial momenta, polarizations, and external and internal momentum magnitudes. The denominators $D_Q$ are specified in~\eqref{gr:trees}. Thus $\ord_{k_i}\Psi_n\ge0$ on every leg.}

\condition{6}{Locality and minimal {flat-space} power counting}
\begingroup
In de Sitter space, analytically continuing to vanishing total energy $E_T\to0$ pushes the bulk interaction into the far past ($\eta\to-\infty$), deep inside the horizon where the spacetime curvature becomes negligible. The leading singularity therefore probes the flat-space tree amplitude $A$~\cite{MP,Raju}. With $V$ two-derivative vertices and $V-1$ propagators, a flat-space graviton amplitude has momentum degree $\deg A=2V-2(V-1)=2$. We require the wavefunction to respect this power-counting bound at its energy singularities, leaving $A$ itself undetermined.

\emph{(i) Total energy.} Let $b_T$ be the pole order at $E_T=0$. Deep inside the horizon ($\eta\to-\infty$), each massless spin-2 mode $(1-\ii k\eta)e^{\ii k\eta}\sim-\ii k\eta\,e^{\ii k\eta}$ carries an extra factor of $k$ relative to a flat-space asymptotic plane wave $e^{\ii k\eta}$. Stripping these $n$ factors from the leading coefficient gives
\begin{equation}
 {R_T}=\lim_{E_T\to0}\frac{E_T^{b_T}}{k_1\cdots k_n}\gravproj T_n .
 \label{gr:flat}
\end{equation}
Since $\gravproj T_n$ has degree three, the two-derivative bound gives
\begin{equation}
 \deg {R_T}=3+b_T-n\le2\quad\Longrightarrow\quad b_T\le n-1 .
 \label{gr:power}
\end{equation}
When $b_T=n-1$, ${R_T}$ has degree two. For a weaker pole the limit taken with $E_T^{n-1}$ vanishes.

\emph{(ii) Partial energies.} Similarly, taking a partial energy $E_I=\sum_{i\in I}k_i+s_I\to0$ pushes the subdiagram $I$ into the far past. For a pole of order $b_I$ at $E_I=0$, the $r=|I|$ external legs and the internal line joining them to the rest of the tree supply $r+1$ factors of energy. We impose the same power counting independently on the resulting coefficient $A_I$,
\begin{align}
 A_I&=\lim_{E_I\to0}\frac{E_I^{b_I}}{s_I\prod_{i\in I} k_i}\gravproj T_n,\nonumber\\
 \deg A_I&=3+b_I-(r+1)\le2\quad\Longrightarrow\quad b_I\le r .
 \label{gr:endpoint}
\end{align}
Here $A_I$ is left arbitrary (no factorization is assumed); at four points, for instance, this allows a triple pole in $E_T$ and double poles in $E_{12}$ and $E_{34}$ for the $12|34$ channel.

More generally, for any connected subgraph $U$ of a trivalent tree $Q$ with $L_U=|U|+2$ outgoing lines, let $E_U$ be the sum of their energies~\cite{Poly}. The same power counting gives
\begin{equation*}
 3+b_U-L_U\le2\quad\Longrightarrow\quad b_U\le L_U-1=|U|+1.
\end{equation*}
Since each spin-two projector $\Lambda_{ij,kl}(\PP)$ scales as $1/s^4$ at $s=|\PP|\to0$, we also allow up to $1/s_e^4$ for every internal edge $e$ without assuming cancellations. The tree denominators are therefore
\endgroup
\begin{equation}
 D_Q=\prod_{e\,{\rm internal}}s_e^4
       \prod_{U\,{\rm connected}}E_U^{|U|+1} ,
 \label{gr:trees}
\end{equation}
where numerators may cancel any denominator factor, and these energy bounds survive Ward completion (Appendix~\ref{gr:app:ward}).

\topic{External energy poles}
Although the TT representative $\Psi_n$ has no external energy poles, reconstructing the full tensor $T_n$ can introduce them. How singular can they be?

Suppose that, for an external leg with momentum $\p$ and polarization $\e$,
\[
 T_n=k^\alpha R+\cdots,\qquad k=|\p|,\qquad \alpha<0.
\]
Since the momentum $\p$ merges with other momenta on the right-hand side of~\eqref{gr:fullward}, the Ward source is regular at generic $k=0$. Hence $\p\cdot\partial_{\e}R=0$. Acting with~\eqref{gr:generator} and collecting the most singular terms gives
\[
 K^\mu T_n=\alpha k^{\alpha-2}\Big[
 \underbrace{(3-\alpha)p^\mu}_{\text{orbital}}
 -\underbrace{2(\p\cdot\e)\partial_{\e}^{\mu}}_{\text{spin}}
 \Big]R+\cdots.
\]
The conformal Ward identity therefore requires
\[
 (3-\alpha)p^\mu R=2(\p\cdot\e)\partial_{\e}^{\mu}R.
\]

Choose $\q,\mathbf r$ such that $\{\p,\q,\mathbf r\}$ form a basis. With
\[
 x=\e\cdot\p,\qquad y=\e\cdot\q,\qquad z=\e\cdot\mathbf r,
\]
the most general spin-two structure is
\[
 R=Ax^2+By^2+Cz^2+Dxy+Exz+Fyz.
\]
The left-hand side of the Ward identity is proportional to $p^\mu$. Comparing the coefficients of $q^\mu$ and $r^\mu$ on the right-hand side gives
\[
 \begin{aligned}
  2By+Dx+Fz&=0,\\
  2Cz+Ex+Fy&=0.
 \end{aligned}
\]
Since $x,y,z$ are independent, only $R=Ax^2$ survives. Comparing the coefficient of $p^\mu$ then gives
\[
 3-\alpha=4\qquad\Longrightarrow\qquad\alpha=-1.
\]
Thus conformal symmetry fixes both the maximal pole order and the polarization dependence of its residue,
\[
 T_n=\frac{(\e\cdot\p)^2}{k}A+O(1).
\]
This pole vanishes for transverse polarizations.

\topic{Result}
For fixed $T_2$, any two solutions of these six conditions agree at every multiplicity. We fix $T_3$ in Sec.~\ref{gr:four} and prove uniqueness for $n\ge4$ in Secs.~\ref{gr:even}--\ref{gr:sign}.

\section{Three and four {gravitons} without factorization}\label{gr:four}

\topic{Three gravitons}
At three points, locality and power counting allow at most a double pole in $E_T=k_1+k_2+k_3$. Since $T_3$ has degree three and $\Psi_3$ has no external poles, $E_T^2\Psi_3$ is a polynomial of degree five. We write
\begin{equation}
 \Psi_3=\frac{1}{E_T^2}
  \sum_{r=0,2,4}\ \sum_{T\in\mathcal T_r}
  T\,P^T_{5-r}(k_1,k_2,k_3).
 \label{gr:threeansatz}
\end{equation}
The set $\mathcal T_r$ contains all contractions quadratic in each polarization with $r$ factors of $\e_i\cdot\p_j$ and $(6-r)/2$ factors of $\e_i\cdot\e_j$. Momentum conservation expresses all $\p_i\cdot\p_j$ in terms of the $k_i$. Each factor $\e_i\cdot\p_j$ uses one power of momentum, leaving a homogeneous polynomial $P^T_{5-r}$ of degree $5-r$ in the $k_i$. Six such factors would already exceed degree five.

Restoring the longitudinal terms via~\eqref{gr:fullward} (Appendix~\ref{gr:app:ward}) gives
\[
 T_3=\gravproj\Psi_3-\sum_{(i,a,b)}
 {\Bigl({\textstyle\prod\limits_{j<i}}\Lambda_j\Bigr)}
 T_2\big((-\p_b,{\widehat Y_{ia}}),b\big).
\]
{Here and at four points, $\widehat Y$ denotes the merger in~\eqref{gr:Ymatrices} with $\e_i$ on the longitudinal leg replaced by $\mathbf w_i$ of~\eqref{gr:app:complete}.}
As for gluons, we impose the full special conformal Ward identity
\[
 (K_1^\mu+K_2^\mu+K_3^\mu)T_3=0
\]
before restricting to helicity polarizations. These equations fix the TT part uniquely (Appendix~\ref{gr:app:ward}). We recover the result of Ref.~\cite{MP},
\begin{equation}
 \begin{aligned}
 T_3^{\TT}={}&-\frac{1}{16}\!
 \left[\sum_{\rm cyc}(\e_1\cdot\e_2)\,\e_3\cdot(\p_1-\p_2)\right]^2\\
 &\times\left[E_T-\frac{\sum_{i<j}k_i k_j}{E_T}
                   -\frac{k_1 k_2 k_3}{E_T^2}\right].
 \end{aligned}
 \label{gr:threefull}
\end{equation}

\topic{Four {gravitons}}
With $E_{ij}=k_i+k_j+s_{ij}$, the most general {TT} ansatz consistent with Sec.~\ref{gr:setup} reads
\begin{equation}
 \Psi_4=\sum_{ij|kl}
 \frac{N_{ij|kl}}{E_T^3\,{s_{ij}^4} E_{ij}^2 E_{kl}^2},
 \qquad {\deg N_{ij|kl}=14.}
 \label{gr:fouransatz}
\end{equation}
The three partitions are $12|34$, $13|24$, and $14|23$. Each end has three outgoing lines and the full tree has four. We construct the numerator as
\[
 N=\sum_{r=0,2,4,{6,8}}\sum_{T\in\mathcal T_r}
 T\,P^{T}_{{14}-r}({\{k_i\},s_{12},s_{13},s_{14}}),
\]
where $\mathcal T_r$ groups the contractions by the number $r$ of factors of $\e_i\cdot\p_j$. Each of the four polarizations occurs twice, so $r\leq8$ and the remaining $8-r$ polarization vectors contract in pairs. This gives five tensor classes,
\[
 {(\e\cdot\e)^{4-r/2}(\e\cdot\p)^r,\qquad r=0,2,4,6,8.}
\]
Each $P^{T}_{d}$ is a homogeneous polynomial of degree $d$ in the $k_i$ and $s_{ij}$. {For $r=8$, a factor such as $(\p_1\cdot\p_2)^3$ supplies the remaining six powers of momentum.}

The longitudinal leg $i$ can now merge with one or two other legs, giving
\begin{equation}
 \begin{aligned}
  T_4={}&\gravproj\Psi_4\\
  &-\sum_{i=1}^4\Bigl({\textstyle\prod\limits_{j<i}}\Lambda_j\Bigr)
  \sum_{\rm cyc(abc)}\!\Big[
  T_3\big((\p_i+\p_a,{\widehat Y_{ia}}),b,c\big)\\[-2pt]
  &\hspace{7.2em}+T_2\big((-\p_c,{\widehat Y_{iab}}),c\big)\Big].
 \end{aligned}
 \label{gr:fourcompletion}
\end{equation}
For each $i$, we cycle the other three legs $a,b,c$. As in~\eqref{fourcompletion}, the projectors act before the merger so that each term is counted only once. The full $T_2$ and $T_3$ fix the entire sum, leaving only the TT part of $T_4$ to be determined.

We find that the gravitational and conformal Ward identities uniquely fix this TT part, yielding the Einstein four-point coefficient $T_4$. The same bootstrap procedure then fixes $T_5$ and $T_6$ in turn. No factorization input is required.

\endgroup
\begingroup
\interfootnotelinepenalty=10000
\setlength{\abovedisplayskip}{5pt plus 2pt minus 2pt}
\setlength{\belowdisplayskip}{5pt plus 2pt minus 2pt}
\setlength{\belowdisplayshortskip}{4pt plus 1pt minus 2pt}
\section{Uniqueness for gravitons from a cut-free difference}\label{gr:even}

Consider two solutions $T_j$ and $\widetilde T_j$ that agree for $j<n$, with $n\ge{4}$. Write $\widetilde T_n=T_n+\Delta_n$. The sources in~\eqref{gr:fullward} cancel{, including all mergers of several legs}. The difference has degree ${3}$ and satisfies
\begin{align}
 \p_a\cdot\partial_{\e_a}\Delta_n&=0\quad(\forall a),\qquad
 {\partial_{\e_a}^2\Delta_n=0},\nonumber\\
 {\sum_{i=1}^{n}}K_i^\mu\Delta_n&=0 .
 \label{gr:difference}
\end{align}

\topic{The poles of $\Delta_n$}
Section~\ref{gr:sign} will show that the single cuts of $\Delta_n$ vanish, i.e., flipping any one internal root, with all other roots and spatial momenta fixed, leaves the difference invariant,
\begin{equation}
             \Delta_n(s_I)=\Delta_n(-s_I).
 \label{gr:evenness}
\end{equation}
Consider any partial energy $C+s_I$. A pole at $C+s_I=0$ would, by evenness, require a corresponding pole {of the same order} at $C-s_I=0$. Yet no allowed tree diagram contains such a denominator, since every internal energy enters with a positive sign. Consequently,
\begin{equation}
 \underset{C+s_I=0}{\operatorname{Res}}\,{(C+s_I)^{j-1}}\Delta_n=0
 {\quad (0<j\le b)},
 \label{gr:reflected}
\end{equation}
{where $b$ is the allowed pole order.} This eliminates all partial-energy poles.\footnote{Set $s=s_I$. Write $F(s)=\Delta_n(s)=N(s)/(C+s)^{{b}}$ and $F(-s)=N(-s)/(C-s)^{{b}}$, with $N$ regular at generic points of $s=\pm C$. Evenness gives $N(s)(C-s)^{{b}}=N(-s)(C+s)^{{b}}$. At $s=-C$, {$C-s=2C\ne0$ generically, so $N(s)$ vanishes to order at least $b$.} }

The total energy $\EE=\sum_a k_a$, however, is invariant under every internal sign flip. A {pole of order up to $n-1$} at $\EE=0$ therefore remains allowed.

\begingroup
\topic{Internal norm poles}
Besides $1/E_T$ and external $1/k_i$ factors, the ansatz~\eqref{gr:trees} still allows poles up to $1/s_I^4$ from the spin-two projectors. Fix a channel $I$ of $r$ legs, with $\PP=\sum_{a\in I}\p_a$ and $s^2=\PP^2$. At a generic nonzero point on the complex cone $\PP^2=0$, the Laurent expansion is
\begin{equation}
 \Delta_n
 =\frac{A_{-4}}{s^4}+\frac{A_{-3}}{s^3}+\frac{A_{-2}}{s^2}+\frac{A_{-1}}{s}+A_0+sA_1+\cdots.
 \label{gr:null_laurent}
\end{equation}
We apply the special conformal Ward identity in~\eqref{gr:difference} to~\eqref{gr:null_laurent}, {differentiating $s$ through $\PP=\sum_{a\in I}\p_a$}. For a general leading term $s^\alpha A_\alpha$ with $\alpha\ne0$, only generators in $I$ contribute at order $s^{\alpha-2}$. Their sum gives (Appendix~\ref{app:conformal})
\endgroup
\begin{equation}
 \left[P_\nu J^{\mu\nu}-P^\mu\calE
  +{\frac{3-\alpha}{2}}P^\mu\right]A_\alpha = 0,
 \label{gr:indicial_main}
\end{equation}
where $\calE$ and $J^{\mu\nu}$ are the dilatation and rotation generators in $I$ defined in Sec.~\ref{even}. Compared with the Yang--Mills equation~\eqref{indicial_main}, the constant shifts as $(3-\alpha)/2-r\to(3-\alpha)/2$ because each boundary stress tensor has conformal dimension $3$ rather than $2$. Choosing $\PP=\rho(1,\ii,0)$ ($\rho\ne0$) with $L_z=-\ii J^{xy}$, the $x$ component of~\eqref{gr:indicial_main} yields
\begin{equation}
 (\mathcal E+L_z)A_\alpha
  ={\frac{3-\alpha}{2}}A_\alpha.
 \label{gr:weights}
\end{equation}
{As for gluons, $\calE+L_z$ has only integer eigenvalues in our rational ansatz. A leading $1/s^4$ ($\alpha=-4$) would require the half-integer weight $7/2$, which can never be matched in~\eqref{gr:weights} unless $A_{-4}=0$. By evenness, $A_{-3}=A_{-1}=0$; the remaining leading $1/s^2$ ($\alpha=-2$) would then require weight $5/2$, forcing $A_{-2}=0$ as well. Thus no internal norm pole remains.}

As shown in Sec.~\ref{gr:setup}, each external energy $k_i$ admits at most a simple pole.

\topic{Gauge invariance excludes the remaining ambiguity}
Consider the full tensor
\begin{equation}
 \Delta_n^{i_1j_1\cdots i_nj_n}
 =\frac{V_n^{i_1j_1\cdots i_nj_n}}{E_T^{n-1}k_1\cdots k_n},
 \qquad \deg V_n=2n+2.
 \label{gr:quartic}
\end{equation}
A missing pole simply gives a common factor. By evenness we may replace each $s_I^2$ by $(\sum_{a\in I}\p_a)^2$. As for gluons, expand the numerator in the external norms,
\begin{equation}
 V_n=P_\varnothing+\sum_i k_iP_i
      +\sum_{i<j}k_ik_jP_{ij}+\cdots.
 \label{gr:normbasis}
\end{equation}
Each $P_S$ is a polynomial of degree $2n+2-|S|$ in the minimal basis of spatial momenta. Since the different $P_S$ sectors are independent, each $P_S$ satisfies the divergence and trace Ward identities separately.

Eliminate $\p_n$ by momentum conservation. Consider the first leg, suppressing all other indices,
\[
 p_1^iP_S^{ij}=0,\qquad P_S^{ii}=0.
\]
Both equations hold separately at each degree in $\p_1$. Since $P_S^{ij}$ is a symmetric three-dimensional tensor, write
\[
 P_S^{ij}=
 \begin{pmatrix}
  P^{xx}&P^{xy}&P^{xz}\\
  P^{xy}&P^{yy}&P^{yz}\\
  P^{xz}&P^{yz}&P^{zz}
 \end{pmatrix}.
\]
In an arbitrary orthonormal basis, setting $\p_1=(s,t,0)$ in the $xy$ plane, transversality gives
\[
 \begin{pmatrix}
  a&b&*\\ b&c&*\\ *&*&*
 \end{pmatrix}
 \begin{pmatrix}s\\t\\0\end{pmatrix}=0,
\]
or, for the first two rows,
\[
 as+bt=0,\qquad bs+ct=0.
\]
Setting $s=0$ gives $b(0,t)=0$, while setting $t=0$ gives $b(s,0)=0$. Hence $b$ must contain both $s$ and $t$,
\[
 b=-stH(s,t).
\]
Substituting back, we obtain
\begin{equation}
 \begin{pmatrix}a&b\\b&c\end{pmatrix}
 =H(s,t)\begin{pmatrix}t^2&-st\\-st&s^2\end{pmatrix},
 \label{gr:plane}
\end{equation}
where $H(s,t)$ is a polynomial. Thus transversality requires at least two powers of $\p_1$; in the $xy$ plane this block is $H(s,t)(\p_1\times\hat{\mathbf z})^i(\p_1\times\hat{\mathbf z})^j$, and more generally at quadratic order $P_S^{ij}=\epsilon^{iab}\epsilon^{jcd}p_{1,a}p_{1,c}M_{bd}$ with a symmetric $\p_1$-independent tensor $M_{bd}$.

\emph{Can the quadratic term survive?} At quadratic order $H$ is a constant $A$ on the $xy$ plane, and similarly constants $B$ and $C$ on the $xz$ and $yz$ planes. Using tracelessness ($P^{ii}=0$) to fill in the remaining diagonal entry on each plane gives
\begin{align*}
 P_S^{ij}(p_x,p_y,0) &=
 \begin{pmatrix}
  Ap_y^2 & -Ap_xp_y & * \\
  -Ap_xp_y & Ap_x^2 & * \\
  * & * & -A(p_x^2+p_y^2)
 \end{pmatrix}, \\
 P_S^{ij}(p_x,0,p_z) &=
 \begin{pmatrix}
  Bp_z^2 & * & -Bp_xp_z \\
  * & -B(p_x^2+p_z^2) & * \\
  -Bp_xp_z & * & Bp_x^2
 \end{pmatrix}, \\
 P_S^{ij}(0,p_y,p_z) &=
 \begin{pmatrix}
  -C(p_y^2+p_z^2) & * & * \\
  * & Cp_z^2 & -Cp_yp_z \\
  * & -Cp_yp_z & Cp_y^2
 \end{pmatrix}.
\end{align*}
Since all three restrictions come from the same polynomial $P_S^{ij}(p_x,p_y,p_z)$, matching the coefficients of $p_x^2$, $p_y^2$, and $p_z^2$ in the diagonal entries gives
\begin{align*}
 P^{xx}\!:\qquad & A = B = -C, \\
 P^{yy}\!:\qquad & A = C = -B, \\
 P^{zz}\!:\qquad & B = C = -A,
\end{align*}
and hence $A=B=C=0$. Since the orthonormal axes are arbitrary, we may choose the $xy$ plane to contain both $\p_1$ and $\e_1$. \begingroup
We then have
\[
 \setlength{\arraycolsep}{3pt}
 e_1^i e_1^j P_S^{ij}=
 \begin{pmatrix}e_x&e_y&0\end{pmatrix}
 \begin{pmatrix}
  0&0&*\\
  0&0&*\\
  *&*&0
 \end{pmatrix}
 \begin{pmatrix}e_x\\e_y\\0\end{pmatrix}
 =0.
\]
This holds for arbitrary polarizations, excluding the entire quadratic term.\endgroup

We conclude that each independent momentum must appear at least three times. Fixing the directions of the first $n-1$ momenta,
\[
 \p_i=x_i\uu_i,\qquad i=1,\ldots,n-1,
\]
we must therefore have
\[
 P_S=x_1^3\cdots x_{n-1}^3R_S.
\]
The last momentum is
\[
 \p_n=-\sum_{i=1}^{n-1}x_i\uu_i.
\]
For $n\ge4$, we may trade any three $x_i$ along linearly independent directions for the three components of $\p_n$, keeping all other $x_i$ fixed. Since the prefactor contains no polarizations, $R_S$ still satisfies both Ward identities on the last leg. Applying the same argument to this leg, we find that $R_S$ must have total degree at least three in the chosen variables, say $x_1,x_2,x_3$. Thus a nonzero $P_S$ would require
\begin{equation}
 3n\le\deg P_S=2n+2-|S|,
 \label{gr:allward}
\end{equation}
which is impossible for $n\ge4$. Consequently,
\[
 \Delta_n=0.
\]

\endgroup
\begingroup
\setlength{\abovedisplayskip}{5pt plus 2pt minus 2pt}
\setlength{\belowdisplayskip}{5pt plus 2pt minus 2pt}
\setlength{\abovedisplayshortskip}{3pt plus 1pt}
\section{Unique single cuts for gravitons from Ward identities}\label{gr:sign}

Suppose there is a channel for which $\Delta_n(s_I)\ne\Delta_n(-s_I)$. Among all such channels, choose one with the fewest external legs on its smaller side. Denote this side by $I$ and write $r=|I|\ge2$, $\PP=\sum_{i\in I}\p_i$, and $s=s_I$ with $s^2=\PP^2$.

Suppose we have $\Delta_n(s_J)\ne\Delta_n(-s_J)$ for some proper subchannel $J\subsetneq I$. Then $J$ would give a counterexample to~\eqref{gr:evenness} with fewer than $r$ legs, contrary to our choice of $I$. Thus $\Delta_n(s_J)=\Delta_n(-s_J)$ for every such $J$. As shown in Sec.~\ref{gr:even}, this evenness excludes poles at $s_J=0$ and all partial-energy poles involving $s_J$. We can replace any remaining $s_J^2$ by $(\sum_{j\in J}\p_j)^2$.

We can now isolate the possible pole at $\sum_{i\in I}k_i+s=0$ by keeping all other energies nonzero. Its pole order is at most $r$, the external energy poles are at most simple, and Sec.~\ref{gr:even} has already excluded $1/s^4$, so we can write locally
\begin{equation}
 \Delta_n(s)=\frac{N(s)}
 {s^3\bigl(\sum_{i\in I}k_i+s\bigr)^r\prod_{i\in I}k_i},
 \label{gr:oddenergy}
\end{equation}
where $N(s)$ is regular. We make no assumption about how $N(s)$ changes under $s\to-s$.

\topic{The first odd term}
Subtracting the two Laurent expansions leaves only odd powers of $s$,
\begin{equation}
 h(s)=\Delta_n(s)-\Delta_n(-s)
 =2\!\left(\frac{A_{-3}}{s^3}+\frac{A_{-1}}{s}+sA_1+\cdots\!\right).
 \label{gr:firstodd}
\end{equation}
Since Eq.~\eqref{gr:difference} holds for either sign of $s$, we have $\p_a\cdot\partial_{\e_a}h(s)=0$ and $\partial_{\e_a}^2 h(s)=0$ for every leg, together with ${\sum_{i=1}^{n}}K_i^\mu h(s)=0$.

Let $\alpha\in\{-3,-1,1,3,\ldots\}$ be the first odd power with $A_\alpha\ne0$. At order $s^{\alpha-2}$ the conformal equation gives~\eqref{gr:indicial_main} for $A_\alpha$. Choose $\PP=\rho(1,\ii,0)$ with $\rho\ne0$ and eliminate $\p_r=\PP-\sum_{i<r}\p_i$. The $x$ and $z$ components of~\eqref{gr:indicial_main} then give
\begin{equation}
 (\calE+L_z)A_\alpha
  =\frac{3-\alpha}{2}A_\alpha,
 \qquad L_+A_\alpha=0 ,
 \label{gr:oddweight}
\end{equation}
where $\calE$ and $\LL$ act on $\p_1,\ldots,\p_{r-1}$ and $\e_1,\ldots,\e_r$ at fixed $\PP$ (with $L_+=L_x+\ii L_y$).

\topic{Three powers per graviton}
For $\alpha=-3$, clearing the partial-energy pole in~\eqref{gr:oddenergy} gives
\begin{equation}
 \Bigl(\sum_{i\in I}k_i\Bigr)^{\!r} A_{-3}
 =\frac{N(0)}{\prod_{i\in I}k_i}.
 \label{gr:clearedweight}
\end{equation}
At fixed $\PP$, Eq.~\eqref{gr:oddweight} gives the eigenvalue of $\calE+L_z$ on $A_{-3}$ as $(3+3)/2=3$. The energy factor on the left of~\eqref{gr:clearedweight} raises this eigenvalue to $r+3$. Since $L_+A_{-3}=0$, the $L_z$ eigenvalues are nonnegative. Thus $(\sum_{i\in I}k_i)^r A_{-3}$ contains at most $r+3$ net powers of the momenta in $I$.

At fixed $\PP$, transversality and tracelessness still require at least three powers of momentum per graviton (Appendix~\ref{app:direct}). A nonzero $A_{-3}$ would therefore require
\begin{equation}
 3r\le r+3.
 \label{gr:degreeweight}
\end{equation}
Already for $r=2$, we need six powers but have at most five. Hence $A_{-3}=0$.

With $A_{-4}=A_{-3}=0$, a leading $1/s^2$ in $\Delta_n(s)$ would require the eigenvalue $5/2$ in~\eqref{gr:weights}, so $A_{-2}=0$ as well, leaving at most a simple pole. For $A_{-1}=\lim_{s\to0}s\Delta_n(s)$, the $\calE+L_z$ eigenvalue is $2$. Clearing the same denominator raises it to $r+2<3r$. Thus $A_{-1}=0$.

Could $h(s)$ start at $s$ or higher? Let $a=\sum_{i\in I}k_i$. Substituting~\eqref{gr:oddenergy} into~\eqref{gr:firstodd} gives a common partial-energy denominator
\[
 (a+s)^r(a-s)^r=(a^2-s^2)^r\xrightarrow{s\to0}a^{2r}.
\]
Clearing it therefore multiplies the first nonzero coefficient $2A_\alpha$ by $a^{2r}$. For $\alpha\ge1$, the $\calE+L_z$ eigenvalue of $A_\alpha$ is at most one by~\eqref{gr:oddweight}, so a nonzero $A_\alpha$ would require
\begin{equation}
 3r\le 2r+1 .
 \label{gr:oddgap}
\end{equation}
Since $r\ge2$, this excludes every positive odd power.

Thus $h(s)=0$, contradicting our choice of $I$. It follows that $\Delta_n(s_I)=\Delta_n(-s_I)$ for every channel. Section~\ref{gr:even} then gives $\widetilde T_n=T_n$, completing the proof.
\endgroup

\section{Discussion}
\begingroup
\setlength{\abovedisplayskip}{5pt plus 2pt minus 2pt}
\setlength{\belowdisplayskip}{5pt plus 2pt minus 2pt}
\setlength{\abovedisplayshortskip}{3pt plus 1pt}
\setlength{\belowdisplayshortskip}{4pt plus 1pt minus 1pt}

\emph{Relaxing tree-level pole compatibility.}---In both Yang--Mills theory and gravity, we have assumed that all poles appearing in a given term are compatible with a single tree diagram. This assumption can actually be relaxed.

Consider four gluons, for example. No tree diagram contains both $E_{12}$ and $E_{23}$ in its denominator. Nevertheless, we can start directly from the more general ansatz
\[
 \Psi_4=\frac{N_8}{E_T s^2 t^2 E_{12}E_{23}E_{34}E_{41}},
\]
where $s=|\p_1+\p_2|$, $t=|\p_2+\p_3|$, and $N_8$ is an arbitrary polynomial of degree eight consistent with the polarization and discrete symmetries.

\begingroup
The higher numerator degree does not imply higher-derivative interactions. Indeed, simply bringing the two channels in Eq.~\eqref{fouransatz} to a common denominator raises the numerator degree from four to eight, enlarging the ansatz by allowing more powers of momentum in the numerator. Another reason higher-derivative interactions are excluded when relaxing tree-level pole compatibility is that extra derivatives typically introduce additional powers of conformal time $\eta$ in the bulk time integral, resulting in higher-order total- or partial-energy poles---for example, an $F^4$ contact interaction gives $\Psi_4^{F^4}\propto N_4^{F^4}\int_{-\infty}^{0}\dd\eta\,\eta^4 e^{\ii E_T\eta}\propto N_4^{F^4}/E_T^5$.
\par\endgroup

Even with this enlarged ansatz, the conformal and gauge Ward identities, together with minimal power counting, uniquely determine the full four-point function. We have checked that the same holds at four, five, and six points for both Yang--Mills theory and gravity.

At these multiplicities, uniqueness persists when the tree-compatibility restriction is relaxed, while the allowed pole locations and bounds on their orders are retained.

\emph{Can rationality follow from symmetry?}---Throughout this Letter, we have assumed that the wavefunction coefficients are rational functions of the spatial momenta and their magnitudes. Could this assumption also be relaxed?

The two-point functions~\eqref{two} and~\eqref{gr:two} are manifestly rational. At three points, as shown in Secs.~\ref{four} and~\ref{gr:four}, the gauge Ward identities completely determine the longitudinal components from the two-point functions, leaving only the transverse components to be determined by conformal symmetry.

Since the special conformal Ward identities are second-order differential equations, one might expect their solutions to contain logarithms. Suppose that the first such logarithm appears at $n$ points. Writing $X_n=J_n$ or $T_n$, consider, for example,
\[
 X_n=R_n+F_n\log\frac{E_T}{E_I},
\]
where $R_n$ and $F_n$ are rational functions and $E_I$ is a partial energy.

Since all lower-point coefficients are rational, the right-hand sides of the gauge Ward identities~\eqref{ward} and~\eqref{gr:fullward} contain no logarithms. Consequently,
\[
 \p_a\cdot\partial_{\e_a}F_n=0,\qquad a=1,\ldots,n,
\]
together with $\partial_{\e_a}^2 F_n=0$ for gravity.

Furthermore, whenever a momentum derivative acts on the logarithm, the logarithm disappears. Thus
\[
 \begin{aligned}
  0&=\sum_i K_i^\mu X_n\\
   &=\log\frac{E_T}{E_I}\sum_i K_i^\mu F_n
     +\text{rational terms}.
 \end{aligned}
\]
The logarithmic term in the conformal Ward identity must therefore vanish,
\[
 \sum_i K_i^\mu F_n=0.
\]
Dilatation invariance likewise fixes the momentum degree of $F_n$ to be $3-n$ for gluons and three for gravitons.

Remarkably, $F_n$ satisfies precisely the same homogeneous Ward identities as the ambiguity $\Delta_n$ studied in this Letter. If $F_n$ obeys the same pole bounds, the arguments of Secs.~\ref{four}--\ref{sign} and~\ref{gr:four}--\ref{gr:sign} immediately imply
\[
 F_n=0.
\]

It remains to understand whether the coefficients of the logarithms necessarily obey the same pole bounds as the wavefunction itself. If so, our argument would exclude logarithmic corrections of this form.
\par\endgroup

\section{Conclusion and Outlook}
\begingroup\leavevmode%
We have shown that boundary symmetries and locality, together with minimal power counting, uniquely determine the full tree-level Yang--Mills and graviton wavefunctions in $\mathrm{dS}_4$ at arbitrary multiplicity within a rational ansatz. While gluon wavefunctions have only simple energy poles, graviton wavefunctions can develop total-energy poles of order $n-1$ and partial-energy poles of increasingly high orders. The flat-space amplitude captures only the leading total-energy singularity. Remarkably, boundary symmetries fix the entire hierarchy of subleading singularities, as well as the contact contributions invisible to partial-energy factorization. No flat-space amplitude, factorization residue, or cutting rule is required as input. In this sense, tree-level unitarity emerges from symmetry and locality, extending the flat-space results of Refs.~\cite{ART,Rodina} to cosmological wavefunctions.

To what extent can bulk locality itself emerge from boundary symmetries? In our bootstrap, locality enters through two distinct requirements. The first specifies the allowed singularities and their maximal orders. The second requires that the poles appearing in each term be compatible with a single tree diagram. Remarkably, we find that the latter requirement can be relaxed at four, five, and six points in both Yang--Mills theory and Einstein gravity without affecting uniqueness.

One interesting direction for future work is to extend our analysis to higher-spin gravity, where the enlarged symmetry may place even stronger constraints on the analytic structure of cosmological observables. In particular, while we have taken the locations of the singularities as input, it is natural to ask whether these could themselves be determined by symmetry. An intriguing example arises in minimal higher-spin gravity in $\mathrm{dS}_4$, where the late-time scalar four-point function exhibits a novel singularity at $st+k_1k_3+k_2k_4=0$, involving two distinct exchange channels, while the familiar total- and partial-energy singularities are absent~\cite{DeLeeHS}. Can this analytic structure be derived directly from higher-spin Ward identities?
\par\endgroup

\topic{Acknowledgments}
Y.M. is supported by the National Natural Science Foundation of China under Grant Nos.~12225510 and 12447101, and by the New Cornerstone Science Foundation.
This work does not rely on external datasets.
OpenAI Codex (GPT-6) assisted with the analytical derivations, symbolic checks, literature review, and preparation of the manuscript.

\appendix
\begingroup
\setlength{\abovedisplayskip}{5pt plus 2pt minus 2pt}
\setlength{\belowdisplayskip}{5pt plus 2pt minus 2pt}
\setlength{\belowdisplayshortskip}{4pt plus 1pt minus 2pt}

\section{Conformal bounds for both spins}\label{app:conformal}

\begingroup
\topic{Momentum conservation}
Let $\QQ=\sum_i\p_i$ and $K^\mu=\sum_{i=1}^n K_i^\mu$. Two rotationally invariant extensions of degree $w$ that agree at $\QQ=0$ differ locally by $\QQ\cdot\mathbf Z$, with $\deg\mathbf Z=w-1$. Using $J^{\mu\nu}Z_\nu=2Z^\mu$ for the total rotation, we find
\[
 \left.K^\mu(\QQ\cdot\mathbf Z)\right|_{\QQ=0}
 =2\big[2-(w-1)+(w-3)\big]Z^\mu=0 .
\]
Here $w-3$ is $-n$ for gluons~\eqref{generator} and zero for gravitons~\eqref{gr:generator}. Thus either extension gives the same Ward identity.
\endgroup

\topic{Differentiating a channel norm}
For spin $\ell=1,2$ the operator dimension is $\ell+1$. The generators~\eqref{generator} and~\eqref{gr:generator} differ only in the term $2(\ell-2)\partial_a^\mu$. Set $\PP=\sum_{a\in I}\p_a$, $s^2=\PP^2$ and $r=|I|$. For $a\in I$,
\[
 \partial_a^\mu s^\alpha=\alpha P^\mu s^{\alpha-2},
 \qquad \partial_a^2s^\alpha=\alpha(\alpha+1)s^{\alpha-2}.
\]
In $K^\mu(s^\alpha A)$ the mixed derivatives on leg $a$ give
\[
 2\alpha s^{\alpha-2}\big[P_\nu(p_a^\mu\partial_a^\nu-p_a^\nu\partial_a^\mu)
       -P^\mu\p_a\cdot\partial_a\big]A.
\]
The spin term adds the polarization rotation. Summing over the channel and including the derivatives acting on $s^\alpha$ alone gives
\begin{equation}
 \begin{aligned}
 K^\mu(s^\alpha A)&=s^\alpha K^\mu A+2\alpha s^{\alpha-2}
    (\calB^\mu+w_\alpha P^\mu)A,\\
 \calB^\mu&=P_\nu J^{\mu\nu}-P^\mu\calE,\\
 w_\alpha&=\frac{3-\alpha}{2}+(\ell-2)r .
 \end{aligned}
 \label{app:productK}
\end{equation}
For a leading power $\alpha\ne0$ the bracket must annihilate $A$ on the cone. Since $\calB^\mu P^\nu=-\PP^2\delta^{\mu\nu}$, we can hold $\PP$ fixed there.

\topic{Rotation weights}
Choose $\PP=\rho(1,\ii,0)$, $\rho\ne0$, and eliminate $\p_r=\PP-\sum_{i<r}\p_i$. Now $\calE$ counts the $r-1$ independent momenta, and $\LL=-\ii\sum_y y\times\partial_y$ rotates these momenta and all $r$ polarizations. Since $\calB^x=-\rho(\calE+L_z)$ and $\calB^z=\rho L_+$,
\begin{equation}
 (\calE+L_z)A=w_\alpha A,\qquad L_+ A=0 .
 \label{app:raising}
\end{equation}

Why must the first eigenvalue be integral? Resolve each vector along $(\PP,\bar\PP,\hat z)$ with $\bar\PP=(1,-\ii,0)/(2\rho)$, so $\bar\PP^2=0$ and $\PP\cdot\bar\PP=1$. The transformation generated by $\calE+L_z$ acts on its components as
\begin{equation}
 \begin{aligned}
 (a,b,c)_{\rm mom}&\longmapsto(a,\lambda^2 b,\lambda c),\\
 (a,b,c)_{\rm pol}&\longmapsto(a/\lambda,\lambda b,c).
 \end{aligned}
 \label{app:flow}
\end{equation}
This fixes $\PP$. Norms within $I$ scale as $\lambda$, and spectator norms are fixed. A mixed sum involving a proper subset of the spectators generically has nonzero squared norm at $\lambda=0$, so its square root is analytic there. A rational coefficient admits only integral Laurent powers of $\lambda$. Thus a negative even power of $s$ cannot be the leading term for either spin.

At fixed polynomial degree, $L_+f=0$ selects a highest weight in a finite-dimensional rotation representation. Hence $L_z f=m_z f$ implies $m_z\ge0$ for nonzero $f$.

\section{Counting momenta in one channel}\label{app:direct}

In Secs.~\ref{sign} and~\ref{gr:sign} we count momenta in $I$ at fixed nonzero null $\PP$ and fixed spectator data.

\topic{Independent roots}
After eliminating one momentum, distinct splits up to complement give distinct irreducible rank-three quadrics as squared norms. No nonempty product of these quadrics is a rational square. The roots therefore admit independent sign flips, and analytic continuation preserves the Ward equations. Once poles are cleared, sign averaging isolates each term $c_S\prod_{j\in S}s_j$ with rational $c_S$. Its square has no poles, so $c_S$ is polynomial since the squared norms are distinct irreducible factors.

For the reflection argument, transfer momentum between two legs in one block of a partition but in different blocks of another. The first energy stays fixed. The second varies unless two block momenta are parallel, a condition of codimension two. Thus distinct partitions cannot share a pole surface. For the same partition, flipping one sign preserves an energy zero only if the flipped norm vanishes. This is an extra condition since there are at least three blocks.

\topic{Isolating the channel}
Set $\PP=\rho(1,\ii,0)$ with $\rho\ne0$. Vary the $r-1$ independent relative momenta in
\begin{equation}
 \p_i=\PP/r+\q_i,\qquad \sum_{i\in I}\q_i=0 .
 \label{center}
\end{equation}
At the center $\q_i=0$, every $k_i$ in $I$ vanishes but every $\p_i$ is nonzero.

Eliminate one spectator momentum and set the others to $\lambda_a\hat z$ with $\lambda_a>0$. Represent each cut by the side avoiding the eliminated leg. If it contains a spectator, its momentum at the center has the form $\Lambda\hat z+b\PP$, where $\Lambda$ is a positive sum of the $\lambda_a$. Its square is $\Lambda^2$. Choose the root $+\Lambda$. These roots retain positive real parts on an open set of spectator data.

A connected set of $v$ cubic vertices partitions the external legs into $v+2$ blocks. If two or more blocks contain spectators, their energy sum has positive real part. Otherwise all spectators lie in one block. Every other block must be a singleton in $I$, since a larger block would define an excluded subchannel. The spectator block cannot contain a leg of $I$ either, since its complement would then define such a subchannel. Only $\sum_{i\in I}k_i+s$ can therefore vanish.

Fix a generic nonzero null $\PP$ and eliminate one leg on each side. Apart from $s$, the remaining radicands are squares of nonconstant affine vector sums. Their independent-momentum coefficients and shift by $\PP$ distinguish the splits up to complement. They remain distinct irreducible quadrics, so a nonzero rational coefficient on the cone cannot vanish identically on the chosen open branch.

\topic{Clearing the poles}
Write $a=\sum_{i\in I}k_i$, $X=\prod_{i\in I}k_i$ and let $b=1$ for gluons and $b=r$ for gravitons. By~\eqref{oddenergy} and~\eqref{gr:oddenergy},
\[
 N(s)=s^{2\ell-1}X(a+s)^b\Delta_n(s)
\]
is regular at generic points of all the remaining pole surfaces near the center. On each leg $i\in I$ the longitudinal residue in Secs.~\ref{setup} and~\ref{gr:setup} also makes $\p_i\times_i N$ divisible by $k_i$. The cross product acts on one index of leg $i$.

To check regularity at intersections, separate the even and odd parts in each root $s,k_i$. Divide each odd part by the corresponding root. The resulting Cartesian coefficients have no poles on any hypersurface and hence are analytic. This applies equally to $(\p_i\times_i N)/k_i$. At $s=0$ the quadrics $(\PP/r+\q_i)^2$ remain distinct. Even for $r=2$ the two quadrics $\q_1^2\pm\PP\cdot\q_1$ are tangent but distinct. A loop around a generic point of one flips only its root.

Let $s^\alpha A_\alpha$ be the first odd term of $\Delta_n$. If $\alpha<0$, Eq.~\eqref{app:raising} excludes any more singular even term, so $N(s)$ starts with $s^{2\ell-1+\alpha}Xa^b A_\alpha$. If $\alpha>0$, clear both energy denominators in $h(s)$,
\[
 \frac{(a-s)^b N(s)+(a+s)^b N(-s)}{2}
 =s^{2\ell-1}X(a^2-s^2)^b\frac{h(s)}2.
\]
In either case the leading coefficient is
\begin{equation}
 U=Xa^c A_\alpha,\qquad
 c=\begin{cases} b,&\alpha<0,\\ 2b,&\alpha>0 .\end{cases}
 \label{leadingclear}
\end{equation}
The root products are independent at $s=0$, so vanishing there implies divisibility by $s$. Dividing out $s^{2\ell-1+\alpha}$ preserves the factor $k_i$ in the cross product, since $k_i$ is generically nonzero on $s=0$. Thus $\p_i\times_i U=k_i W_i$ with $W_i$ regular.

\topic{Upper bound}
Expand the leading coefficient as
\begin{equation}
 U=\sum_{S\subseteq I}\Bigl(\prod_{i\in S}k_i\Bigr)
 U_S(\q_1,\ldots,\q_{r-1}).
 \label{channelroots}
\end{equation}
Both $\calE+L_z$ and $L_+$ fix $\PP$ and act on $\q_i$ as on $\p_i$. Each $k_i$ has weight one and is annihilated by $L_+$. Hence a Taylor term $f$ of degree $d$ in $U_S$ satisfies
\[
 L_z f=(w_\alpha+c+r-|S|-d)f,\qquad L_+ f=0 .
\]
By Appendix~\ref{app:conformal} the eigenvalue is nonnegative for $f\ne0$. Thus the series terminates. Translating back from $\q_i$ to $\p_i$ preserves the degree, giving
\[
 \deg_I U_S\le w_\alpha+c+r-|S|.
\]

\topic{Removing the external norms}
For $i\notin S$, compare the coefficient of $\prod_{j\in S}k_j$ in $\p_i\times_i U=k_i W_i$. On the right it can only arise from a term in $W_i$ already containing $k_i$. Thus $\p_i\times_i U_S$ is divisible by $k_i^2=\p_i^2$. This divisibility holds polynomially by irreducibility of the quadric.

Each $U_S$ inherits transversality and, for gravity, tracelessness, since the Ward operators act only on polarizations. Writing one index of leg $i$ as $\mathbf V$, we obtain

\begin{equation}
 \mathbf V'=-\frac{\p_i\times\mathbf V}{\p_i^2},
 \qquad \mathbf V=\p_i\times\mathbf V' .
 \label{app:rotations}
\end{equation}
The new polynomial is transverse and has degree one less~\cite{Eps}. For spin two, a quarter turn on one index of a symmetric traceless tensor in the transverse plane preserves both symmetry and tracelessness. The quadrics $\p_i^2$ are pairwise coprime, so all $r-|S|$ divisions can be made together. For $U_S\ne0$ the result is a nonzero polynomial $T$ with
\begin{equation}
 \deg_I T\le\deg_I U_S-(r-|S|)\le w_\alpha+c .
 \label{app:cost}
\end{equation}

\topic{Four gluons at zero total momentum}
The same division proves the four-point statement in Sec.~\ref{even}. In~\eqref{normbasis}, $\deg P_S=4-|S|$. For $i\notin S$, the longitudinal residue again makes $\p_i\times_i P_S$ divisible by $\p_i^2$. The four quadrics remain pairwise coprime after eliminating $\p_4$. Applying~\eqref{app:rotations} on the $4-|S|$ remaining legs leaves a constant transverse tensor. Its contraction with every $\p_1$ vanishes, so it is zero. Thus $V_4=0$.

\topic{One power per gluon at fixed $\PP\ne0$}
For each $i<r$, a term independent of $\p_i$ would give an uncanceled linear term under $\e_i\to\p_i$, as in Sec.~\ref{even}. Thus every monomial in the channel polynomial $T$ contains all $r-1$ independent momenta.

Could degree $r-1$ suffice? Each momentum would then occur exactly once. With $\p_r=\PP-\sum_{i<r}\p_i$, the last Ward identity reads
\begin{equation}
 T|_{\e_r=\PP}=\sum_{i<r}T|_{\e_r=\p_i}.
 \label{lastleg}
\end{equation}
Rescale $\p_i$ alone. Only the $i$th term on the right is quadratic in the scale factor, so it vanishes. This holds for every $i$, hence the left side also vanishes.

A bilinear form vanishing on equal arguments is antisymmetric. Thus $T$ is antisymmetric in each pair $(\e_r,\p_i)$ by~\eqref{lastleg}, and in $(\p_i,\e_i)$ by transversality. These swaps generate all permutations of the $2r-1$ arguments. The resulting alternating form vanishes with $\PP$ in any slot. In a basis $\{\PP,\mathbf u,\mathbf v\}$ only two vectors remain to fill at least three slots. Repetition forces $T=0$, a contradiction. Hence $\deg T\ge r$. But $w_\alpha+c\le3-r$, giving~\eqref{degreeweight}.

\topic{Three powers per graviton}
For the first $r-1$ independent momenta, Sec.~\ref{gr:even} gives the lower bound $m=3(r-1)$. We must still count the last leg, even for $r=2$, where both legs depend on just one vector.

Suppose $d=\deg T\le m+2$. Write $\QQ=\sum_{i<r}\p_i$. We want to put the last leg in each coordinate plane without constraining the first $r-1$ momenta. For this purpose introduce one scale $\tau$,
\begin{equation}
 \begin{aligned}
 \widehat T&=\tau^d T(\p_1/\tau,\ldots,\p_{r-1}/\tau),\\
 \p_r&=\tau\PP-\QQ .
 \end{aligned}
 \label{gr:fixedscale}
\end{equation}
This is a polynomial since $d=\deg T$. For $\tau\ne0$ the momenta entering $T$ sum to $\PP$, and rescaling a momentum does not change transversality. The identities extend to $\tau=0$ by polynomiality. We return to $\tau=1$ at the end.

Choose orthonormal axes with $P_x P_y P_z\ne0$, possible even for a nonzero null $\PP$. Set $\tau_z=Q_z/P_z$. At $\tau=\tau_z$ the last momentum lies in the $xy$ plane,
\[
 \p_r=(s,t,0),\qquad
 s=\tau_z P_x-Q_x,\quad t=\tau_z P_y-Q_y .
\]
These are independent linear forms in the first $r-1$ momenta. By~\eqref{gr:plane}, the $(xx,xy,yy)$ components of $\widehat T$ at $\tau_z$ are $H_z(t^2,-st,s^2)$, with $H_z$ a polynomial of degree at most $d-2\le m$. It still satisfies the first $r-1$ Ward identities. Neither substituting $\tau_z$ nor removing scalar factors acts on those indices. Define $H_x,H_y$ cyclically.

\emph{Where two planes meet.} Unlike the constants in Sec.~\ref{gr:even}, the $H_i$ can depend on the first $r-1$ momenta. We can compare $H_y$ and $H_z$ directly when $\tau_y=\tau_z$. Both planes then give the same last momentum along $x$. Its transverse diagonal components are $s^2H_y$ and $s^2H_z$. Their sum vanishes by tracelessness. Since $s$ is generically nonzero there, $H_y+H_z$ vanishes on the hyperplane $\tau_y=\tau_z$. Hence
\[
 H_y+H_z=(\tau_y-\tau_z)G_x,\qquad
 \deg G_x\le m-1 .
\]
But $G_x$ still satisfies the first $r-1$ Ward identities, which require degree at least $m$. For two legs, for instance, $G_x$ would be at most quadratic and TT on the first leg, precisely the case excluded in Sec.~\ref{gr:even}. Thus $G_x=0$. The relation holds everywhere. Cycling the axes gives
\[
 H_y+H_z=H_z+H_x=H_x+H_y=0.
\]
All three blocks vanish. At $\tau=1$ choose the $xy$ plane to contain the last momentum and an arbitrary test vector. For generic real choices of both, the axes can satisfy $P_xP_yP_z\ne0$. The other momenta may be complex to maintain their sum. The contraction with two copies of the test vector vanishes, hence so does $T$ by symmetry and polynomial continuation.

Hence $\deg_I T\ge m+3=3r$, as required in Sec.~\ref{gr:sign}.

\endgroup

\begingroup
\setlength{\abovedisplayskip}{3.5pt plus 2pt minus 1.5pt}
\setlength{\belowdisplayskip}{3.5pt plus 2pt minus 1.5pt}
\setlength{\belowdisplayshortskip}{3pt plus 1pt minus 1.5pt}
\setlength{\jot}{2pt}

\section{Gravitational Ward identities and the three-point function}\label{gr:app:ward}

\topic{Reconstructing the full tensor}
For a symmetric polarization $X$, write $X=\Lambda X+a\id+R$ with $a=\tr(\Pi X)/2$ and $R_{ij}=p_i w_j+w_i p_j$. The trace drops out by~\eqref{gr:traceless}. Projecting the legs in order as in~\eqref{fourcompletion} gives
\begin{align}
 \mathbf w&=\frac{X\p}{k^2}
 -\frac{(\p\cdot X\p)\p}{2k^4}-\frac{a\p}{2k^2},\nonumber\\
 T_n&=\gravproj\Psi_n+
 \sum_{i=1}^n\Bigl(\prod_{j<i}\Lambda_j\Bigr)
 T_n(\ldots,R_i,\ldots).
 \label{gr:app:complete}
\end{align}
Each term selects the first longitudinal leg. In~\eqref{gr:Ymatrices} use $\mathbf w_i$ in place of $\e_i$ on that leg and project earlier legs before the merger. The sum for $T_3$ in Sec.~\ref{gr:four} runs over all six permutations $(i,a,b)$ of $(1,2,3)$.

\topic{The nonlinear source}
With $D=\operatorname{ad}_\gamma$ and $(\partial\xi)_{ij}=\partial_j\xi_i$, the identity $e^{-\gamma}\delta e^\gamma=(1-e^{-D})\delta\gamma/D$ gives
\begin{equation}
 \begin{aligned}
 \delta_\xi\gamma={}&\xi\cdot\partial\gamma
 +\tfrac D2\big(\partial\xi-(\partial\xi)^\tp\big)\\
 &+\tfrac D2\coth(\tfrac D2)\big(\partial\xi+(\partial\xi)^\tp\big).
 \end{aligned}
 \label{gr:metric}
\end{equation}
Expanding in $D$ gives~\eqref{gr:Ymatrices}. Each power of $\gamma$ selects one further leg to merge in~\eqref{gr:fullward}.
The projectors introduce only external denominators. In a merger, replace the merged leaf of a lower-point tree by a subtree carrying the merged legs. Each old connected set has the same outgoing lines, so its energy bound is unchanged. By Sec.~\ref{gr:setup} a merged leaf contributes at most one inverse norm.

\topic{The three-point polynomial}
Fix three generic complex null polarizations $\e_i$. Each transverse momentum has the form
\[
 \p_i=c_i\e_i+k_i\uu_i,\qquad
 \uu_i\cdot\e_i=0,\qquad \uu_i^2=1 ,
\]
with $\uu_i$ fixed on each branch. The $\e_i$ form a basis, so $\sum_i c_i\e_i=-\sum_i k_i\uu_i$ fixes the $c_i$ linearly in the three independent $k_i$. Thus each $\e_i\cdot\p_j$ supplies one power of the $k_i$.

On these polarizations $\Psi_3$ agrees with $T_3^{\TT}$. Every term in $E_T^2\Psi_3$ has degree $r+(5-r)=5$ in the $k_i$, so for each choice of helicities we obtain
\begin{equation}
 P=E_T^2 T_3^{\TT}=\sum_{\substack{a,b,c\ge0\\a+b+c=5}}
 C_{abc}\,k_1^a k_2^b k_3^c .
 \label{gr:cubicpoly}
\end{equation}
There are $\binom{7}{2}=21$ coefficients per helicity component.

\topic{Solving the three-point Ward identities}
The full conformal equation fixes the direction of the residue at $k_i=0$ (Sec.~\ref{gr:setup}). This suffices to determine the quintic.
Let $N_3$ denote the cyclic sum in~\eqref{threeansatz}. Keep $\e_1$ unrestricted and take helicities on legs 2 and 3. Writing $d=\e_2\cdot\e_3$, the two mergers in~\eqref{gr:fullward} and~\eqref{gr:two} give
\begin{align*}
 \p_1\cdot\partial_{\e_1} T_3
 &=-\tfrac18(k_3^3-k_2^3)d\,N_3\\
 &\quad+\tfrac18(k_3^3+k_2^3)d^2(\p_1\cdot\e_1).
\end{align*}
Since $\p_1\cdot\partial_{\e_1}N_3=(k_3^2-k_2^2)d$, the combination
\[
 T_3+\frac{N_3^2}{16}\frac{k_3^3-k_2^3}{k_3^2-k_2^2}
 -\frac{k_3^3+k_2^3}{16}d^2\e_1^2
\]
is transverse on leg 1. We may therefore replace a helicity vector $\e_1$ by $\e_1-\p_1/c_1=-k_1\uu_1/c_1$. At a generic point of $k_1=0$ we have $c_1\ne0$. Contraction with $\uu_1$ on both indices stays finite since $\uu_1\cdot\p_1=k_1$ and the residue is longitudinal. The combination is thus $O(k_1^2)$. Returning to $\e_1^2=0$ and multiplying by $E_T^2$ gives
\begin{align*}
 P={}&-\frac{N_3^2}{16}(k_2+k_3+2k_1)\\
 &\quad\times(k_2^2+k_2k_3+k_3^2)+O(k_1^2).
\end{align*}
Here $N_3$ retains its full $k_1$ dependence. This fixes the six coefficients with $a=0$ and the five with $a=1$. Cycling the legs fixes all 21, since no degree-five monomial can contain $(k_1k_2k_3)^2$. The three expansions agree on their overlaps and give
\[
 P=-\frac{N_3^2}{16}\left(\sum_i k_i^3+
     2\sum_{i\ne j}k_i^2 k_j+2k_1k_2k_3\right),
\]
which yields~\eqref{gr:threefull}. The two helicities span the TT tensors on each leg. Equation~\eqref{gr:app:complete} restores the full answer.

\endgroup

\end{document}